\documentclass[pra,amsmath,twocolumn,showpacs]{revtex4-1}
\usepackage{bm}
\usepackage{amssymb}
\usepackage{graphicx,xcolor}
\usepackage{amsmath,graphicx}
\usepackage{csquotes}
 \usepackage{float}
\begin{document}
\def\la{{\langle}}
\def\u{\hat U}
\def\uu{\hat u}
\def\B{\hat B}
\def\lm{\lambda}
\def\q{\quad}
\def\X{\ra\la}
\def\om{\omega}
\def\Om{\Omega}
\def\t{\tau}
\def\f{\varphi}
\def\g{\psi}
\def\e{\epsilon}
\def\n{\\ \nonumber}
\def\ra{{\rangle}}
\def\Ep{{\mathcal{E}}}
\def\omga{{\epsilon}}
\def\t{{\tau}}
\def\i{{\underline i}}
\def\f{{\phi}}
\def\ff{{\varphi}}
\def\M{\hat {\mathcal N}}
\def\pii{{\hat \pi}}
\def\rh{{\hat \rho}}
\def\x{{\ra\la}}
\def\h{\hat{h}}
\def\H{\hat{H}}
\def\R{\text{Re}}
\def\Tr{\text{Tr}}
\def\nn{\alpha}
\def\nnn{\beta}
\def\a{\hat a}
\def\aa{\alpha}
\def\nm{{\underline n}}
\def\e{\enquote}
\def\b{\beta}
\title{Time-dependent Landauer's formula for all types of quantum statistics}
%
%
\author {D. Sokolovski$^{a,b}$}
\affiliation{$^a$ Departmentd of Chemical Physics, University of the Basque Country,  Leioa, Spain}
\affiliation{$^b$ IKERBASQUE, Basque Foundation for Science, E-48011 Bilbao, Spain}
\begin{center}
\today
\end{center}
\begin{abstract}
We give a simple general proof that the time dependent Landauer formula must have the same form 
for all types of statistics obeyed by non-interacting carriers, and derive inequalities satisfied by 
the populations of one-particle levels. Examples are provided in the tunnelling Hamiltonian framework. 
Delay in the response of the tunnelling current to harmonic driving in the non-Markovian case is described is some detail.
\end{abstract}

%
%
\maketitle

%
%
\section{Introduction}
The celebrated Landauer-B\"uttiker (L-B) formula, relating electrical resistance to scattering properties of the conductor, 
was proposed about seventy years ago \cite{Land1}, 
but continued to be a subject of discussion, modification \cite{Butt1}, and 
application to date (for recent developments see, e.g., \cite{LBprl} and the comprehensive list of references therein.)
Although developed originally for non-interacting fermions in the so-called single-electron approach (SEA), the
formula has been successfully applied to non-interacting bosons, such as cold atoms \cite{LBbos_at}, photons \cite{LBbos_phot}, and phonons \cite{LBbos_phon}.
The formula can be extended to describe transport in the presence of time-dependent external fields \cite{LBtd1}, 
where the transmission coefficient acquires time dependence \cite{LBtd2}.  
\newline
In this paper we give a simple explanation why the time-dependent Landauer-B\"uttiker formula must retain the same 
form for non-interacting fermions, bosons, and distinguishable particles. We also derive inequalities for the populations
of one.particle levels, and apply the theory to tunnelling transmission, using the tunnelling Hamiltonian (TH) framework \cite{tunnH}.
\newline
In sect II we establish a useful relation between populations of one-particle levels in different one-particle bases.
In Sect. III we apply it to the time evolution of the populations for a system of non-interacting particles. 
In Sect. IV we specify the analysis to transport of carriers between two reservoirs. Time-independent (L-B) formula is recovered 
in Sect. V with the help of the Fermi's Golden Rule \cite{Fermi}, and is extended to the time-dependent case in Sect. VI. 
Harmonic driving of a tunnelling junction is discussed in Sect. VII, where the delayed response of the current is related 
to a \e{memory} effect in the transmission coefficient. A brief discussion of the case where two reservoirs are separated 
by a quantum dot can be found in Sect. VIII. Our conclusions are summarised in Sect. IX. 

\section{A useful relation between the populations}
Consider first a single particle in a state $|\Phi\ra$, and two different orthonormal bases, $|\f_i\ra$ and $|\g_i\ra$.
Suppose one knows only the probabilities of finding the particles in the states $|\f_i\ra$ $f(\f_i)\equiv \la \Phi|\f_i\ra\la \f_i|\Phi\ra$, and wishes to evaluate  the same probabilities, $f(\g_i)$, in the second basis. In general, this is not possible, since one has to know also 
the off-diagonal terms (coherences) $\la \Phi|\f_j\ra\la \f_i|\Phi\ra$ for $j\ne i$. It is, however, possible if the particle is in a mixed state, 
and its density operator is diagonal in the basis $|\f_i\ra$, 
 \begin{eqnarray}\label{a1}
\rh = \sum_i |\f_i\ra w_i\la \f_i|
 \end{eqnarray}
where the probabilities $w_i$ sum up to unity. Indeed, one easily finds
 \begin{eqnarray}\label{a2}
f(\g_j)=\Tr[|\g_i\ra\la \g_j|\rh]=\sum_i |\la \g_j|\f_i\ra|^2 w_i. 
 \end{eqnarray}
This result is readily extended to a system of $N$ non-interacting distinguishable (D)  particles, 
in a $\nu$-dimensional Hilbert space, provided the density matrix is diagonal in the basis of product states, 
 \begin{eqnarray}\label{a3}
\rh^D=\sum_\i |\Phi^D_\i(\f)\ra w_\i\la \Phi^D_\i(\f)|, \q\q\q\n
|\Phi^D_\i(\f)\ra \equiv  \prod_{\nn=1}^N|\f_{i_\nn}\ra^{(\nn)}\q\q\q 
 \end{eqnarray}
where the superscript $(\nn)$ labels a particle, $\sum_\i \equiv \sum_{i_1...i_N=1}^\nu$, and $\sum_\i  w_\i=1$. 
Now the population of the $|\g_j\ra$ is found by averaging the operator $\M^D(\g_j)\equiv \sum_\nn{ | \g_j\ra^{(\nn)}}\la \g_j|^{(\nn)}$, and one has
 \begin{eqnarray}\label{a4}
f^D(\g_j)=\Tr\left [\M^D(\g_j)\rh^D\right ]=\sum_{i}|\la \g_j|\f_i\ra|^2f^D(\f_i). 
 \end{eqnarray}
where $f^D(\f_i) = Tr[\M(\f_i)\rh^D] =   \sum_{\i}w_\i\sum_\nn \delta_{ii_\nn}$ is the mean number of particles in the state $|\f_i\ra$.
(We have expanded $|\g_j\ra=\sum_i |\f_i\ra\la \f_i| \g_j\ra$ and used $Tr[\f_{i'}\ra\la \f_i|\rh^D]=0$ if $i\ne i'$.) 
\newline
It is easy to see that exactly the same result is obtained for $N$ non-interacting fermions (F) and bosons (B), if their density operator is diagonal in the occupation number representation,  
 \begin{eqnarray}\label{a5}
\rh^{F,B}=\sum_\nm |\Phi^{F,B}_\nm(\f)\ra w_\nm\la \Phi^{F,B}_\nm(\f)|
 \end{eqnarray}
where the (anti)symmetrised wave functions are given by ($0!=1$ and $\delta_{ij}$ is the Kronecker delta)
 \begin{eqnarray}\label{a6}
|\Phi^{F,B}_{\nm}(\f)\ra\equiv |n_1n_2...\ra=\q\q\q\q\q\q\n
\frac{\delta_{N\sum n_k}}{\sqrt{\prod_{k=1}^\infty n_k!}}\prod_{k=1}^\infty  [\a^+(\f_k)]^{n_k}|vac\ra.\q\q\q
 \end{eqnarray}
 Here $\a^+(\f_k)$ creates a particle in the state $|\f_k\ra$, and the usual commutation relations are assumed for $\a^+$ and $\a$.
 Equations (\ref{a5}) and (\ref{a6}) are valid for both statistics, with the restriction $n_k=0,1$ for fermions, and $0\le n_k\le N$ for bosons. 
 \newline
  The population of a one-particle state $|\g_j\ra$ is found by averaging the second-quantised version of the opeartor $\M^D(\g_j)$, 
  $\M(\g_j)=\a^+(\g_j)\a(\g_j)$, where $\a^+(\g_j)$ creates a particle in a state $|\g_j\ra$.
 Creation operators transform as kets \cite{FeynS}, 
  \begin{eqnarray}\label{a7}
\a^+(\g_j)=\sum_i a^+(\f_i)\la \f_i| \g_j\ra,
 \end{eqnarray}
 and inserting (\ref{a7}) and its conjugate into $\M(\g_j)$  we recover the relation (\ref{a4}) already established for distinguishable particles,
  \begin{eqnarray}\label{a8}
f^{F,B} (\g_j)=\Tr[\a^+(\g_j)\a(\g_j)\rh^{F,B}]=\n
\sum_{i}|\la \g_j|\f_i\ra|^2f^{F,B}(\f_i). \q\q\q
 \end{eqnarray}
 [We have used $Tr[\a^+(\f_{i'})\a(\f_i)\rh^{F,B}]=\sum_\nm  w_\nm\la \Phi^{F,B}_\nm| \a^+(\f_{i'})\a(\f_i)  |\Phi^{F,B}_\nm\ra=f^{F,B}(\f_i)\delta_{ii'}$.] 
 Thus, whenever the distribution $f(\f_i)$ is possible for all three types of particles, the populations $f(\g_j)$ will also agree. 
 Clearly the absence (in these sense) of statistical effects in populations has to do with the fact that one-particle densities provide only a crude description of a many-body system. A more detailed study, e.g., of the probabilities to find a given number of particles in a chosen state $|\g_j\ra$ (full counting statistics), would yield different  results for fermions, bosons, and distinguishables.
 Next we apply (\ref{a4}) and (\ref{a8}) to study evolution of the populations
where in the case where a system of non-interacting particles is exposed to an external field. 
\section { Non-interacting particles in an external field}
Consider first a system of $N$ non-interacting distinguishable particles particles prepared at $t=0$ in the
mixed state (\ref{a3}) and acted upon, between $t=0$ and $t$, by a time-dependent external field. The field rotates
the one-particle basis, turning a $|\f_i\ra$ into $|\f^t_i\ra=\u(t)|\f_i\ra$, thus evolving  $|\Phi^D_\i(\f)\ra$ in Eq.(\ref{a3}) into $|\Phi^D_\i(\f^t)\ra$.
Once the field is switched off, the populations in the original basis $|\f_i\ra$ are given by Eq.(\ref{a4}), where we need to  replace 
$|\f_i\ra \to  |\f^t_i\ra$ and  $|\g_j\ra \to  |\f_j\ra$ ($\hbar=1$ is used throughout the paper). Equation (\ref{a4}) now reads
 \begin{eqnarray}\label{b1}
f_t^D(\f_j)=\sum_{i}|\la \f_j|\u(t)|\f_i\ra|^2f_0^D(\f_i), 
 \end{eqnarray}
where $f^D_0(\f_i)$ are the initial populations at $t=0$, and $\u(t)=\lim_{M\to \infty}\prod_{m=1}^M\exp[-i \h(mt/M)t/M]$, which reduces to 
 $\exp(-i\h t)$ where single-particle Hamiltonian $\h$ is time-independent.
 \newline 
 For identical particles we can  simply (anti)symmetrise the already evolved states $|\Phi^D_\i(\f^t)\ra$ \cite{FeynS}, 
 and obtain the states (\ref{a6}) with $\a^+(\f_k)$, $\a(\f_k)$ replaced with $\a^+(\f^t_k)$, $\a(\f^t_k)$.
 [Operator $\a^+(\f^t_k)$, which creates a particle in the evolved state $|\f^t_k\ra$ is not to be confused with
 $\a^+(\f_k)$ in the Heisenberg representation]. 
 \newline
 Thus, $f_t^{F,B}(\f^t_i) =f_0^{F,B}(\f_i)$ 
 and, by (\ref{a8}) 
   \begin{eqnarray}\label{b2}
f_t^{F,B}(\f_j)=\sum_{i}|\la \f_j|\u(t)|\f_i\ra|^2f_0^{F,B}(\f_i)
 \end{eqnarray}
   The difference between the three types of particles is, therefore, in the initial distributions, allowed by the relevant symmetry. 
 Completeness condition $\sum_i|\f_i\ra\la \f_i|=1$ and unitarity of $\u(t)$
ensure that  $\sum_{i}|\la \f_j|\u(t)|\f_i\ra|^2=1$, and the populations (\ref{b1}) and  (\ref{b2}) 
lie between the smallest and the largest initial populations, 
   \begin{eqnarray}\label{b3}
\text{min} \left [f_0^{D,F,B}(\f_i)\right ]\le f_t^{D,F,B}(\f_j)\le \text{max}\left [ f_0^{D,F,B}(\f_i)\right ],\q\q
 \end{eqnarray}
 (where $\text{min} \left [f_0^{D,F,B}(\f_i)\right ]=0$ if at least one level is inoccuped at $t=0$).
 For fermions, where $0\le f_0^{F}(\f_i) \le 1$ this guarantees that at no time $f_t^{F}(\f_j)$ can exceed unity. 
 On may think that it is  the Pauli principle, which prohibits fermions from being scattered into already occupied states. 
However, this is not the case. Exactly the same final populations would be obtained for bosons or distinguishables,
should they be prepared so that no more than one particle occupies the same state. 
Initial configurations with $f_0^{D,B} >1$ are available for both (B) and (D) will evolve into identical 
final populations, despite their well known tendency of bosons to \e{bunch together} 
\cite{bunch}.
(see Appendix A for a simple example).
\newline  
We recall that the above analysis is valid  for non-interacting particles of any kind, prepared in a mixed state, 
diagonal in the occupation number representation. Under these conditions the problem reduced to evaluating 
single-particle transition probabilities $p_{\g_j\gets \f_i}(t)=|\la \f_j|\u(t)|\f_i\ra|^2$, as we will discuss next.
Next we apply our findings to transport problem.
\section{Transport of non-interacting particles}
{ Consider a situation where a particle can be found in one of the two. 
reservoirs, to which, for want of a better word, we refer as the \e{left}  ($L$)
and  the \e{right}  ($R$) leads, respectively. 
The complete basis now consists of orthogonal left- and right-side states, 
$\{ |l\ra\}$ and $\{|r\ra\}$,  describing the particle localised 
on the left or on the right. The particle can make transitions between 
any two states, and we are interested in the transfer of the populations 
between the reservoirs.}  At $t=0$, before the  transmission starts, these are
$f_0^L(l)$ and $f_0^R(r)$, respectively.
\newline
By Eq.(\ref{b2}), the population of a state $|r\ra$ at time $t$ is given by
 \begin{eqnarray}\label{c1a}
f_t^R(r)=\sum_l |\la r |\u(t)|l\ra|^2f_0^L(l)+\q\q\q\n
\sum_{r'\ne r} |\la r |\u(t)|r'\ra|^2f_0^R(r') +|\la r |\u(t)|r\ra|^2f_0^R(r).
 \end{eqnarray}
 where we omitted the index $D,F,B$, since (\ref{c1a}) is valid in all three cases.
But  one-particle probability is conserved, 
 \begin{eqnarray}\label{c1}
|\la r |\u(t)|r\ra|^2= 1- \sum_l |\la l |\u(t)|r\ra|^2-\sum_{r'\ne r} |\la r' |\u(t)|r\ra|^2, \q\q
 \end{eqnarray}
so that 
 \begin{eqnarray}\label{c2}
f_t^R(r)=f_0^R(r)+\q\q\q\q\q\q\q\q\q\q\q\q\n
\sum_l \left [|\la r |\u(t)|l\ra|^2 f_0^L(l)-|\la l |\u(t)|r\ra|^2f_0^R(r)\right ]+\n
\sum_{r'\ne r} \left [|\la r |\u(t)|r'\ra|^2f_0^R(r')-|\la r' |\u(t)|r\ra|^2f_0^R(r)\right].
 \end{eqnarray}
 If the particles carry a charge $e$, the total charge in the right reservoir at $t$ becomes
 [the last term in (\ref{c2}) vanishes upon summation] 
  \begin{eqnarray}\label{c3}
q_t^R \equiv e \sum_r f_t^R(r)=q_0^R +\q\q\q\n
e\sum_r \sum_l |\la r |\u(t)|l\ra|^2[f_0^L(l)-f_0^R(r)], 
 \end{eqnarray}
  {\r where we have also assumed the symmetry between direct and reverse 
 processes, 
 $p_{r \gets l}(t)\equiv |\la r |\u(t)|l\ra|^2=|\la l |\u(t)|r\ra|^2 \equiv p_{l \gets r}(t)$.
 [For this to be true it is sufficient that 
 the one-particle Hamiltonian $\h$ is time-independent, and its matrix $\la s'|\h|s \ra$, $s, s'=r,l$ 
 is real (and, therefore, symmetric) in the chosen representation, $\text{Im} \left [\la s'|\h|s\ra\right ]=0$, (see Appendix B)].
A model widely used to describe electron transport across potential barriers in the tunnelling Hamiltonian approximation \cite{tunnH}, which will be  discussed next.}

\section{Landauer formula for the current}
To evaluate the current flowing across the interface separating the reservoirs, 
 \begin{eqnarray}\label{d1}
j(t) \equiv \partial _tq^R(t)=\q\q\q\n
e \sum_r \sum_l \partial _tp_{r\gets l}(t)[f_0^L(l)-f_0^R(r)]
 \end{eqnarray}
one requires only the knowledge of the time derivatives of the transition  probabilities 
$p_{r \gets l}(t)\equiv |\la r |\u(t)|l\ra|^2$. In the time-independent case these are readily given 
by the Fermi's golden rule \cite{Fermi}. 
\newline
In particular, in the tunnelling Hamiltonian (TH) model, the one-particle Hamiltonian is given by (see Fig.1)
 \begin{eqnarray}\label{d2}
\h=\sum_l|l\ra E_l\la l|+\sum_r|r\ra E_r\la r| +\sum_{l,r}[g_{rl}|r\ra\la l|+ h.c.]\q \q 
 \end{eqnarray}
 where in the absence of a magnetic field $g_{rl}$ can be chosen to be real.
    \begin{figure}[h]
\includegraphics[angle=0,width=8.5cm, height= 5cm]{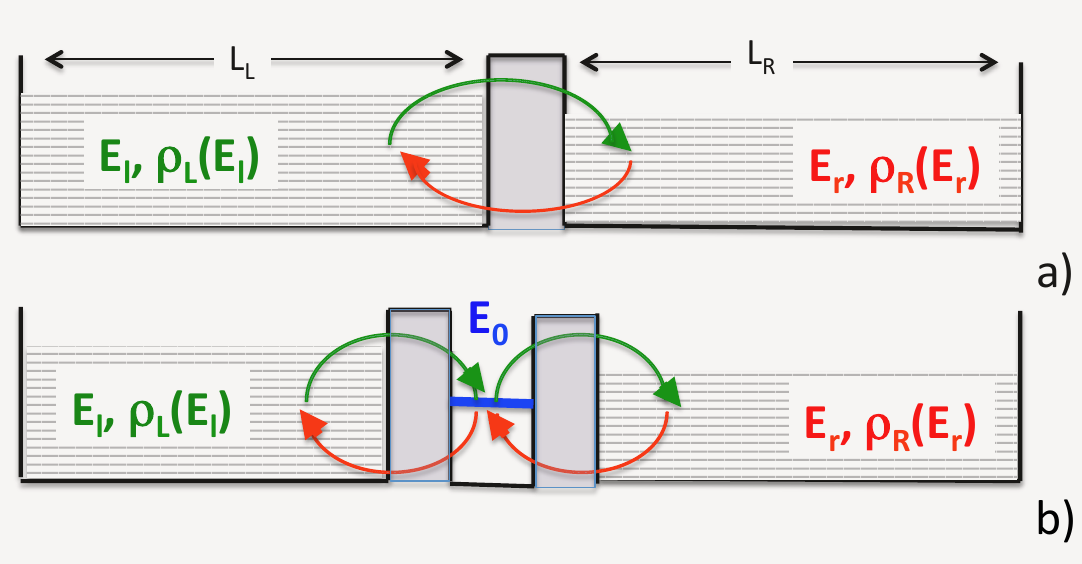}
\caption {a) The left and right reservoirs are separated by a single barrier.
Elementary processes facilitated by the Hamiltonian (\ref{d2}) include direct instantaneous
transfers from left to right and from right to left, as shown by the arrows,
(b) The reservoirs are separated by a single-state quantum dot. The Hamiltonian in Eq.(\ref{l1}) 
allows for transfers between the reservoirs only via the intermediate state.}
\end{figure}  
 As the sizes of the reservoirs $L_L$ and $L_R$ increase, the hopping matrix elements
 $g_{rl}$, proportional to the overlap of the left and right states (see Fig.2), decrease, $g_{rl} \sim 1/\sqrt{L_LL_R}$. 
 At the same time, the states become more dense, and in the continuous list $L_{L,R}\to \infty$  the sums 
 can be replaced by integrals, $\sum_l\sum_r \to \int dE_l dE_R \rho_L(E_L)\rho_R(E_r)$ where the densities of states in the two reservoirs increase as $\rho_L(E_L)\sim L_L$ and
$\rho_L(E_R)\sim L_R$. In this limit transmission of a single particle becomes highly unlikely, yet the large number  
of such particles ensure that the current remains finite. 
\newline
For $g_{rl} \ne g_{rl}(t)$ in the steady state limit $t\to \infty$ the Fermi's 
rule gives \cite{Fermi}
 \begin{eqnarray}\label{d3}
\partial _t p_{r\gets l}(t)= {2\pi} \rho_R(E_l)|\la E_r |\h|E_l\ra|^2\delta(E_r-E_l), 
 \end{eqnarray}
 and the current (\ref{d1}) becomes [$g_{rl}\to g(E_r,E_l)$, $E_l\to E$]
  \begin{eqnarray}\label{d4b}
j(t)= 
{2\pi e} \int dE \rho_L(E)\rho_R(E)\times \n
|g(E,E)|^2[f_0^L(E)-f_0^R(E)] \q\q
 \end{eqnarray}
 Identifying 
   \begin{eqnarray}\label{d4a}
 T(E)\equiv 4\pi^2 \rho_L(E)\rho_R(E)|g(E,E)|^2
  \end{eqnarray}
  with the transmission probability yields 
 the celebrated Landauer formula \cite{Land1}
  \begin{eqnarray}\label{d4}
j(t)= \frac{e}{2\pi}\int dE T(E)[f_0^L(E)-f_0^R(E)]. 
 \end{eqnarray}
We recall that quantum statistical effects enter only via initial distributions $f_0^L(E)$ and $f_0^R(E)$, 
 which may be different for bosons and fermions. The time dependent case is more involved, and we discuss it next.
\section{Tunnelling  current across a time dependent barrier}
The above analysis can be extended to the case where 
$g_{rl}$ are functions of time (one can imagine, for example the barrier 
in Fig.2, whose width changes in time, sufficiently slowly 
not to cause transitions into the states for which the TH approximation (\ref{d2}) fails.)
Transition amplitude for a particle making a single transition between $t=0$ and $t$ from left to right at an unknown time $t'$  
is \cite{FeynH}
 \begin{eqnarray}\label{e1}
\la r |\u(t)|l\ra=\q\q\q\q\q\q\q\q\q\q\q\q\q\q\q\q \n
-i\int_{0}^t \exp(-iE_r(t-t')g_{rl}(t')\exp(-iE_lt') dt'.\q\q
 \end{eqnarray}
The formula for the current can now be written as
  \begin{eqnarray}\label{e3}
j(t)= \frac{e}{2\pi}\times \q\q\q\q\q\q\q\q\q\q\q\q \n
\int dE [T^{R\gets L}(E,t)f_0^L(E)-T^{L\gets R}(E,t)f_0^R(E)]. 
 \end{eqnarray}
where the \e{left-to-right time dependent transmission probability} 
$T^{R\gets L}(E.t)$
 given by 
  \begin{eqnarray}\label{e4}
T^{R\gets L}(E_l)=4\pi  \rho_L(E_l) \int dE_r\rho_R(E_r)
\R\bigg [ g^*(E_r,E_l,t)\q\q\n 
\times\int_0^t d\t \exp[-i(E_r-E_l)\t] g(E_r,E_l,t-\t)]\bigg ],\q\q
 \end{eqnarray}
  and $T^{L\gets R}(E,t)$ is obtained by  replacing in Eqs. (\ref{e4})-(\ref{e4}) $L\to R$, $R\to L$, $l\to r$, and $r\to l$.
  \newline
  We note that in a special case where $\rho_R$ is constant, and the dependence of $g(E_r,E_l,t)$ on the final energy 
  $E_r$ can be neglected, $g(E_r,E_l,t)\approx g(E_l,t)$, we find
    \begin{eqnarray}\label{e5}
T^{R\gets L}(E_l)=4\pi^2  \rho_L(E_l) \rho_R| g(E_l,t)|^2,
 \end{eqnarray}
 so the current follows the variation of the time dependent field faithfully. 
 \newline
 For a non-constant $\rho_R$ one can expect a delayed response.
 The delay is easily evaluated in the case where $\rho_R(E_r)$
is broad, yet vanishes for $E_r\to \pm \infty$. Then
    \begin{eqnarray}\label{e6}
F(E_l,\t) \equiv\int_{-\infty}^{\infty}\rho_R(E_r)\exp[-i(E_r-E_l)\t]dE_r 
 \end{eqnarray}
 is not  exactly proportional to a Dirac delta $\delta(\t)$, but rather rapidly decays as $\t\to \infty$, with the characteristic width $\delta \t$
 inversely proportional to the size of $\rho_R(E_r)$, i.e., to the bandwidth $\Delta E_r$.
 [For example, for $\rho_R(E_r)\sim \exp(-E_r^2/\Delta E_r)$  and $E_l <<\Delta E_r$ 
 one finds $F(E_l,\t)\sim \exp(-\t^2/\t_0^2)$, with $\t_0=2/\Delta E_r$.]
 Expanding $g(E_l,t-\t)\approx g(E_l,t)-\partial_t g(E_l,t)\t$ then yields
     \begin{eqnarray}\label{e7}
T^{R\gets L}(E_l)\approx 4\pi  \rho_L(E_l)\times \q\q\q\q\q\q\q\q \n
\R\bigg [\aa_0|g(E_l,t)|^2-\aa_1g^*(E_l,t)\partial_t g(E_l,t)\bigg ]
 \end{eqnarray}
 where $\aa_n(E_l) \equiv \int_0^t \t^n F(E_l,\t)d\t$. 
 It is easy to check that if $\rho_R(E_r)=\rho_R(-E_r)$ then 
  \begin{eqnarray}\label{e8}
\R[\aa_0]\to_{t\to \infty} 2\pi \rho_R(E_l)
 \end{eqnarray}
 Next we study the delay in the current's response to a small periodic  driving. 
 {\color{black} \section {Harmonic driving}}
 Consider  the case where  $\rho_R(E_r) \ne const$ and $g(E_l,t)$ varies periodically with time, however slightly,
  \begin{eqnarray}\label{k-2}
 g(E_l,t)= g_0(E_l) + g_1(E_l)\cos(\om t),
  \end{eqnarray}
 where both $g_0$ and $g_1$ are real, and $g^1/g^0\equiv \beta<<1$. 
 Then, neglecting terms $\sim \beta^2$ from (\ref{e5}) we have
  {\color{black}
   \begin{eqnarray}\label{k-1a}
 T^{R\gets L}(E_l)\approx 4\pi  \rho_L(E_l)[g^0(E_l)]^2\times \q\q\q\q\q\q\q\q\n
\bigg \{\tilde \aa_0+\beta \sqrt{4\tilde \aa_0^2+\tilde \aa_1^2}  \cos[\om (t-t_0)]\bigg \}
  \end{eqnarray}
  where $\tilde \aa_n\equiv \R[\aa_n]$ and the time delay is given by 
 \begin{eqnarray}\label{k-1}
 t_0=\om^{-1}\arctan\bigg(\frac{\om \tilde \aa_1}{2\tilde \aa_0} \bigg)\sim_{\Delta E_r \to \infty} 1/\Delta E_r.
  \end{eqnarray}}
where we used the fact  that the ratio $\tilde \aa_1/\tilde \aa_0>0$ is typically of order of the width $\Delta \t$ of $F(E_l,\t)$ in Eq.(\ref{e6})
  and, therefore, inversely proportional to the band width $\Delta E_r$, $\tilde \aa_1/\tilde \aa_1\sim \Delta \t \sim 1/\Delta E_r$.
  Note also that $t_0$ tends to a finite value in the low frequency limit  $\om \to 0$.
 \newline
 It is instructive to see why the current depends on the global properties of $\rho_R(E_r)$ in the 
 long term (steady) limit $t\to \infty$. Consider 
 \begin{eqnarray}\label{k1}
 g(E_r,E_l,t)= \sum_{k=-1,0,1}g_{k}(E_l)\exp(\om_k t)
  \end{eqnarray}
 Inserting (\ref{k1}) into (\ref{e4}) and taking the limit $t\to \infty$ first yields several terms
 (we assume that all $g_k$ are real valued)
 \begin{eqnarray}\label{k2}
T^{R\gets L}(E,t)\equiv T^{R\gets L}_1(E,t) + T^{R\gets L}_2(E,t)=\q\n 
  2\pi\rho_L(E)\sum_{s,k=-1,0,1}g_{s}(E) g_{k}(E)\int dE_r \rho(E_r)\times\n
  \bigg \{ \frac{\sin[(\om_k-\om_s)t]+\sin[(E_r-E+\om_s)t] }{E_r-E+\om_k}\q\n
 +\frac{\sin[(\om_s-\om_k)t]+\sin[(E_r-E+\om_k)t] }{E_r-E+\om_s}\bigg \}
 \end{eqnarray}
 where $T^{R\gets L}_1(E,t)$ and $T^{R\gets L}_2(E,t)$ contain the diagonal 
 ($s=k$) and non-diagonal  ($s\ne k$) terms, respectively. 
For $T^{R\gets L}_1(E,t)$ and $t \to \infty$, the integrand in (\ref{k2}) is localised near $E_l+k\om$ (see Fig.2),
 which  yields a constant current [since $\lim_{t\to \infty} \frac{\sin xt}{x}=\pi \delta (x)$],
  \begin{eqnarray}\label{k3}
 T^{R\gets L}_1(E,t) \to 4\pi^2\rho_L(E)\times\q\q\q\q\q\q\n
  \sum_{k=-1,0,1} \rho_R(E+\om_k)|g_{k}(E)|^2.\q\q
 \end{eqnarray}
This can be obtained by applying the Fermi's golden rule to the three transitions where the particle can leave its energy unchanged,
 or either emit or absorb 
 one quantum $\om$ of energy  (we are in the first order of perturbation theory). 
  Note that the FGR terms probe $\rho_R(E_r)$ locally,  at $E$, and $E\pm \om$.
 \newline
 The terms with $s\ne k$ in the remaining sum,  responsible for the oscillations superimposed 
 on the constant current (\ref{k3}), describe interference between these three channels.  
Indeed, for $\rho_R=const$, by (\ref{e5}) we have
   \begin{eqnarray}\label{k4}
 T^{R\gets L}_2(E,t) \approx 8\pi^2  \rho_L(E_l) \rho_R\times\q\q\q\q\q \n
 \big [g_0g_{-1} \cos(\om_{-1}t) 
 +  g_0g_{1} \cos(\om_{1}t)\big ] +O(g_{-1}g_1).\q\q
 \end{eqnarray}
 where the oscillations of the current follow that of the field without delay, $t_0=0$. 
Furthermore, for $s\ne k$ the integrand in (\ref{e4}) is distributed over a broader range of $E_r$'. 
This makes $T^{R\gets L}_2(E,t)$ sensitive to the overall shape of $\rho_R(E_r)$.
As a result, for a broad yet not constant $\rho_R$ the oscillations in (\ref{k4}) acquire the delay, given by Eq. (\ref{k-1})
for the $g$ in (\ref{k-2}) (see also Appendix C).
 {\color{black} \section {Transport via quantum dot}}
 In the case where two reservoirs are separated by a quantum dot supporting 
 a single level at $E=E_0$, the
 one-partilcle Hamiltonian takes the form
\begin{eqnarray}\label{l1}
\h=\sum_r|r\ra E_r\la r|+\sum_l|l\ra E_l\la l| +|0\ra E_0\la 0|  \q\q\n
[\sum_{l}|0\ra g_{0l}(t)\la l| +h.c.]
+[\sum_{l}|r\ra g_{r0}(t)\la 0| +h.c.], 
  \end{eqnarray}
  There are various possible scenarios. One  is the transition from 
  the left reservoir to the right one, passing through the quantum dot. 
  To the first non-vanishing (second)  order the transition amplitudes is 
   \begin{eqnarray}\label{l2}
\la r |\u(t)|l\ra=
-\int_{0}^t dt''\int_0^{t''} dt' \exp[-iE_r(t-t'')] \n
\times g_{r0}(t'') 
\exp[-iE_0(t''-t')]g_{0l}(t')\exp(-iE_lt').
 \end{eqnarray}
 The charge transferred to the right reservoir, therefore, is
 $q^{R\gets 0\gets l}(t)=e\int \rho(E_r) |\la r |\u(t)|l\ra|^2dE_r$. In the Markovian limit 
 $\rho_R(E_r) g_R(E_r,E_0,t)\equiv \rho_R g_R(E_0,t) = const(E_r)$ integration over $E_r$ yields 
    \begin{eqnarray}\label{l2a}
q^{R\gets 0\gets l}(t)=e\pi \rho_R  \int_{0}^t dt''|g_R(E_0,t'')|^2 \times \q\q\q\q\q\n
\bigg |\int_{0}^{t''} dt' \exp(-iE_0t') 
 g_L(E_0,E_l,t') 
\exp(-iE_lt')\bigg |^2 .
 \end{eqnarray}
 and the current is 
     \begin{eqnarray}\label{l3}
j^{R\gets 0\gets l}(t)=e\pi \rho_R |g_R(E_r,t)|^2 \times \q\q\q\q\q\n
\bigg |\int_{0}^{t} dt' \exp(iE_0t') 
 g_L(E_0,E_l,t') 
\exp(-iE_lt')\bigg |^2.
 \end{eqnarray}
The last term is clearly the probability to be in the intermediate state dot
$|0\ra$ at the time $t$ when instantaneous transfer into the right reservoir occurs.
Furthermore, if  $ g_L(E_0,E_l,t)= const(t)$ we find
      \begin{eqnarray}\label{l4}
j^{R\gets 0\gets l}(t)=e\pi \rho_R |g_R(E_r,t)|^2|g_L(E_0,E_l)|^2  \q\q\q\q\q\n
\times \frac{\sin^2[(E_0-E_l)t/2]}{[(E_0-E_l)/2]^2}.\q\q\q\q\q\q\q
 \end{eqnarray}
 At large times the last factor is $\sim \delta (E_0-E_l) \times t$.
 Summing over a small interval of energies, and sending $t\to \infty$ the gives
 for $j^{R\gets L}(t)\equiv e\int_{E_0-\epsilon}^{E_0+\epsilon} dE_l \rho(E_l) j^{R\gets l}(t)$
  \begin{eqnarray}\label{l5}
 j^{R\gets 0\gets L}(t)
 =e\pi \rho_R  \rho_L |g_R(t)|^2|g_L(E_0,E_0)|^2 t, 
  \end{eqnarray}
  and the current across quantum dot grows linearly with time as the  (we assume that the first order 
  approximation (\ref{l2})  is still valid at $t$).
  Note that by (\ref{b2}) this process is present for all statistics regardless of whether the dot state 
  was initially filled or not. 
  \newline
  The second possible process is the decay of the initially filled quantum dot state into, say, 
  the right reservoir. This is  a first-order process with the amplitude 
     \begin{eqnarray}\label{l6}
\la r |\u(t)|l\ra=
-i \int_{0}^t dt' \exp[-iE_r(t-t')] \n
\times g_{r0}(t') 
\exp[-iE_0(t')].
 \end{eqnarray}
 and in the Markovial limit 
 $\rho_R(E_r) g_R(E_r,E_0,t)\equiv \rho_R g_R(E_0,t) = const(E_r)$
   we easily find the current to be constant, 
      \begin{eqnarray}\label{l7}
j^{R\gets 0}(t)=e\pi \rho_R |g_R(E_0,t)|^2,
 \end{eqnarray} 
 which corresponds to the early stage of the exponential decay of the dot state, where its depletion can still be neglected.
 \newline
  {\color{black} 
 Finally we note that,  according to Eq.(\ref{b3}), the  population of the quantum dot cannot exceed unity at any time if all initial populations are less than, or equal to one. This would be the case for electrons (where this condition is compulsory), 
 but also for bosons and distinguishable particles (for which such an initial configuration is, in principle, possible).}
 \section{Conclusions and discussion}
 In summary, we provide a simple demonstration that, as long a the particles are considered non-interacting, and one is only interested 
 in one-particle densities (populations), quantum statistical effects plays no role, other than in the choice
 of the initial values of the populations. We relied on the simple observation that by knowing
 the populations in the one-particle basis, such that the density operator of a many-particle system 
 is diagonal in the basis of the product (\ref{a3}) or Fock (\ref{a6})  states, one can easily evaluate the populations
 in any other one-particle basis with the help of Eqs.(\ref{a4}) and (\ref{a8}). The approach is readily applied to 
 non-interacting particles in a time-dependent external field, where the two bases in question are connected
 by a unitary evolution in Eq. (\ref{b1}).  Application to transport problems in the tunnelling Hamiltonian approximation
 where one-particle states are divided into groups corresponding to different reservoirs (leads) is then straightforward. 
 \newline
With no interaction between the particles, evaluation of populations, charges and currents  reduces to the calculation of one-particle transition amplitudes \cite{Shm1}-\cite{DShm4}. 
Above we have given several examples, limiting ourselves to the first order perturbation theory in the hopping matrix element, 
 Application of the Fermi's golden rule recovers the original Landauer's formula in the time independent case (\ref{d4}). 
 In the time dependent case the tunnelling probability depends on the past behaviour of the external field
 in the time interval, inversely proportional to the bandwidth. This \e{memory effect} is responsible for the phase delay 
 of the tunnelling current in the case of small harmonic driving. The delay, sensitive to the global properties of the density 
 of states, is caused by interference between the elastic and inelastic channels.
 \newline
 It is readily seen that the populations must obey the inequalities in Eq.(\ref{b3}).
Thus, the population of a quantum dot connecting two reservoirs (see Fig.1.b) will not exceed unity at any time
 if the initial populations of all levels is less or equal to one. This is a necessary condition for non-interaction fermions. 
However, the same initial configuration, arranged for bosons or distinguishables, would result for the same occupation 
of the dot level [cf. Eqs.(\ref{a4}) and (\ref{a8})].  Insensitivity of one-particle populations to quantum statistical effects  is 
understood by noting that the populations provide only a crude description of a many-body system.
Individual probabilities (full quantum statistics) can be very different e.g., for bosons and distinguishable particles, 
(see, e.g., \cite{DSprl}). These differences are, however, ironed out in averaging [cf. Eqs.(\ref{a4}) and (\ref{a8})].

 \section*{Acknowledgements}
\noindent
DS acknowledges financial support by the Grant PID2021-126273NB-I00 funded by MICINN/AEI/10.13039/501100011033 and by \e{ERDF A way of making Europe}, as well as by the Basque Government Grant No. IT1470-22.
  \section*{Appendix A: Several bosons in two dimensions at finite temperature}
 Consider $N$ bosons distributed over two one-particle levels, $|1\ra$ and $|2\ra$, 
 with the energies $E_1=0$ and $E_2=E$, respectively. Initially, the system is in thermal equilibrium 
 at $\beta=kT$, 
and  the statistical sum is given by
\begin{eqnarray}\label{A1}
Z(\beta) = \sum_{n=0}^N \exp(-\beta n E)=\frac{1-\exp(-\b (N+1)E)}{1-\exp(-\b E)},\q
 \end{eqnarray}
For the initial populations of the two levels one has 
\begin{eqnarray}\label{A2}
 f^B_0(2,T)=-\partial_E \ln Z/\b=\q\q\q\q\q\n  
 \frac{(N+1)}{\exp(\b (N+1)E)-1}- \frac{1}{\exp(\b E)-1}, \n
 f^B_0(1,T)=N-f_0^B(2,T).\q\q\q\q\q\q
 \end{eqnarray} 
 \newline
The  one-particle  Hamiltonian facilitates transitions between the levels,  
     \begin{eqnarray}\label{A3}
 \h=E/2-E\sigma_z/2+V\sigma_x, 
 \end{eqnarray}
 and the evolution operator takes the form
     \begin{eqnarray}\label{A4}
 \u(t)=\exp(-iEt/2)\bigg [\cos(\om t)-i\frac{E}{2\om}\sigma_z-i\frac{V}{\om}\sigma_x\bigg ],
 \end{eqnarray}
 where $\om=\sqrt{E^2/4+V^2}$ and $\sigma_{x,z}$ are the Pauli matrices..
It follows that 
    \begin{eqnarray}\label{A5}
|\la 1|\u(t)|1\ra|^2 =
\cos^2(\om t)+\frac{E^2}{4\om^2}\sin^2(\om t), \n
|\la 1|\u(t)|2\ra|^2 =
 \frac{V^2}{\om^2}\sin^2(\om t).\q\q\q\q\q
 \end{eqnarray}
so the population of the higher level, 
\begin{eqnarray}\label{A6}
f_t(2)= |\la 2|\u(t)|2\ra|^2f_0(2) + |\la 2|\u(t)|1\ra|^2f_0(1),
 \end{eqnarray}
undergoes incomplete Rabi oscillations. The oscillations  vanish 
in the high temperature limit where the populations of the two levels become equal, $f_0(1)=f_0(2)=N/2$ (see Fig.2).
 \begin{figure}[ht]
\includegraphics[angle=0,width=8cm, height= 5cm]{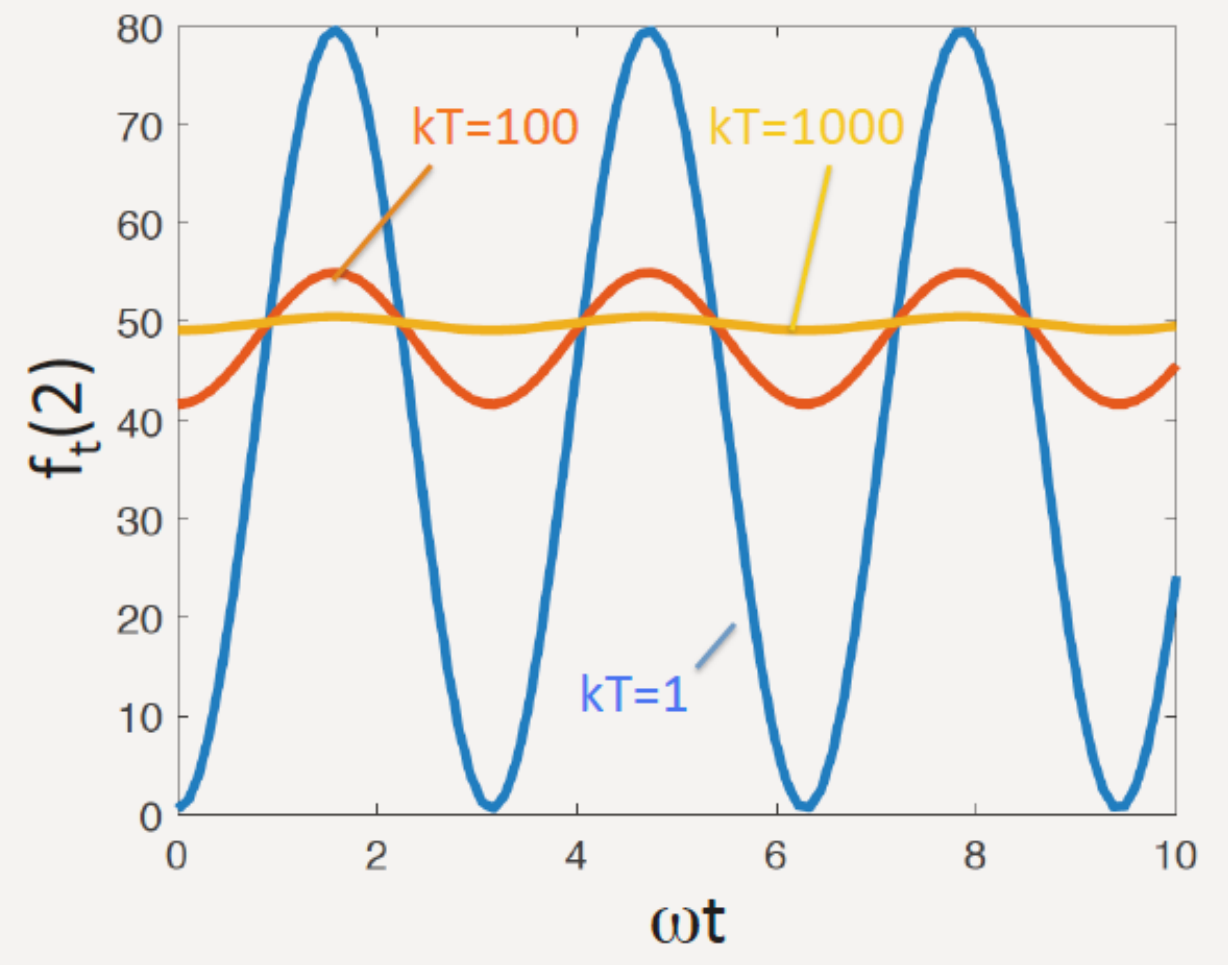}
\caption {Rabi oscillations at different temperatures for $N=100$ bosons and  $E/V=1$.
}
\end{figure} 
  \section*{Appendix B: Symmetry of one-particle transition probabilities}
  It is easy to show that equality $p_{r\gets l}= |\la r|\uu(t)|l\ra|^2=|\la l|\uu(t)|r\ra|^2=p_{l\gets r} \equiv p_{rl}$
holds if the time independent Hamiltonian matrix is real, 
  $h_{rl}\equiv \la r|\h|l\ra= \la l|\h|r\ra=h_{ir}$. Indeed, one finds the matrix of the evolution operator 
  $\u(t)=\exp(-i\h t)=\sum_{n=0}^\infty (-i\h)^n/n!$
 complex symmetric
  \begin{eqnarray}\label{C1}
U_{rl}(t)=U^{(1)}_{rl}(t)+iU^{(2)}_{rl}(t) =U_{lr}(t), 
 \end{eqnarray}
 since $U^{(1)}_{rl}$ and $U^{(2)}_{rl}$, which contain even and odd powers of $h_{rl}=h_{lr}$, respectively, are themselves symmetric.
 Note that the symmetry $p_{r\gets l}=|\u_{rl}(t)|^2 = |\u_{lr}(t)|^2=p_{l\gets r}$ is a representation dependent property, and may not hold for a different basis where $h_{lr}=h_{rl}^*\ne 
 h_{rl}$.
  \newline 
 Note that the symmetry is likely to be lost also in the time dependent case, 
 where the Hamiltonians at different times do not commute, $[\h(t''),\h(t')]\ne 0$,
 even though their matrices are real, 
 as the following simple example demonstrates. 
 \newline
 Let one-particle Hamiltonian be $\h^1$ between $t=0$ and $t_1$, and $\h^2$ between $t_1$ an $t_2$, $[\h^1,\h^2]\ne 0$. 
 Then the evolution operator is a product of two symmetric matrices (see above), which is not itself symmetric, unless the matrices  commute,
    \begin{eqnarray}\label{C2}
U_{lr}(t_2)=[\u^2(t_2-t_1)\u^1(t_1)]_{lr}=\n
[\u^1(t_1)\u^2(t_2-t_1)]_{rl}\ne U_{rl}(t_2).
 \end{eqnarray}
 Conversely, any asymmteric unitary matrix can be expressed as a product of two symmetric unitary matrices, $\u^{1,2}$, each of which has the form
 $\exp(i\hat A_{1,2})$ \cite{unit}. Thus the fact that, in the chosen representation, a time dependent Hamiltonian  is real does not guarantee 
 the symmetry of the probabilities.
  {\color{black} \section*{Appendix C. Oscillations of the tunnelling current}}
  Denote $I_{sk}$ the term in the curly brackets in Eq.(\ref{k2}),
  \begin{eqnarray}\label{B1}
I_{sk}(E_r,t)=\frac{\sin[(\om_k-\om_s)t]+\sin[(E_r-E+\om_s)t] }{E_r-E+\om_k}\q\n
 +\frac{\sin[(\om_s-\om_k)t]+\sin[(E_r-E+\om_k)t] }{E_r-E+\om_s}.
 \end{eqnarray}
Then the sums
    \begin{eqnarray}\label{B2}
    I_1(E_r,t)=\sum_{s=k}I_{sk}(t), \q \text{and}\q I_2(E_r,t)=\sum_{s\ne k}I_{sk}(t)\q\q
 \end{eqnarray}
contribute to $T^{R\gets L}_1(E,t)$ and  $T^{R\gets L}_2(E,t)$, respectively.
The sums are shown in Figs.3a and 3b for  $g_0/\om=1$, $g_1/\om=g_2/\om=0.1$, 
$\om_0=0$, $\om_{-1}=\om_{-1}$, and $t/\om=200$.
At large times $I_1$ in Fig.3a  is localised at $E_r\approx E$ (the sidebands at $E\pm \om$ are small, 
and can be neglected). On the other hand, $I_2$ in Fig.3b  is spread over a much wider range 
of $E_r$. 
   \begin{figure}[H]
\includegraphics[angle=0,width=8cm, height= 4cm]{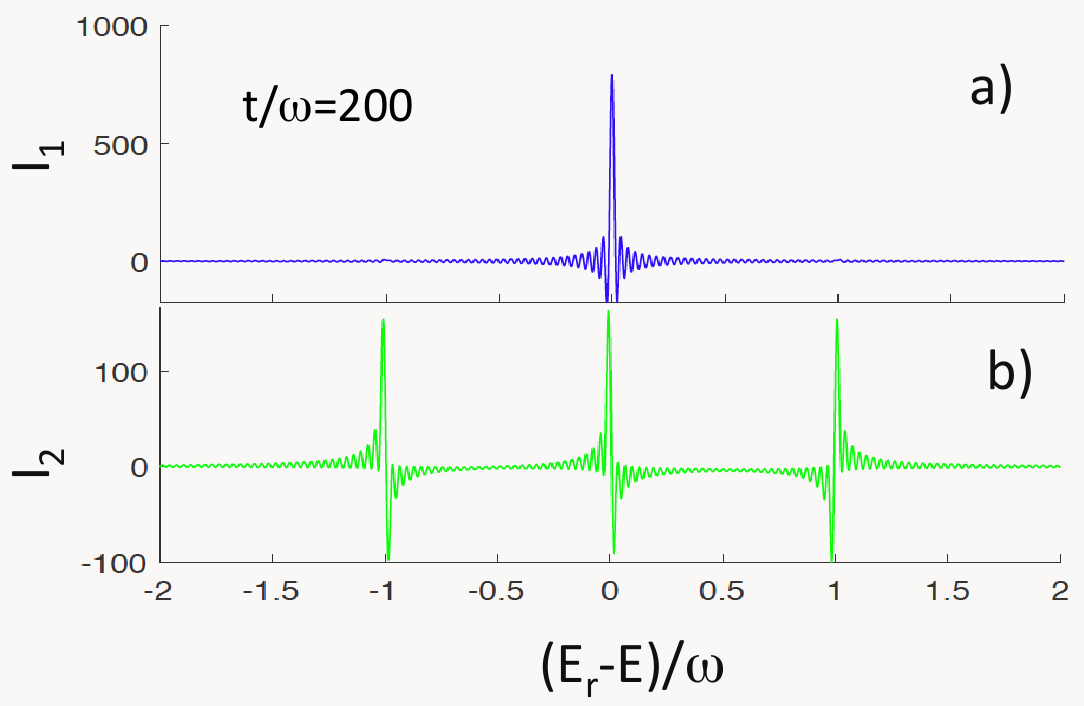}
\caption {$I_1$ and $I_2$ vs. $E_r$ in Eqs.(\ref{B2}) for $g_0/\om=1$, $g_1/\om=g_2/\om=0.1$,  $t/\om=200$.
}
\end{figure}
\begin{figure}[H]
\includegraphics[angle=0,width=8cm, height= 4cm]{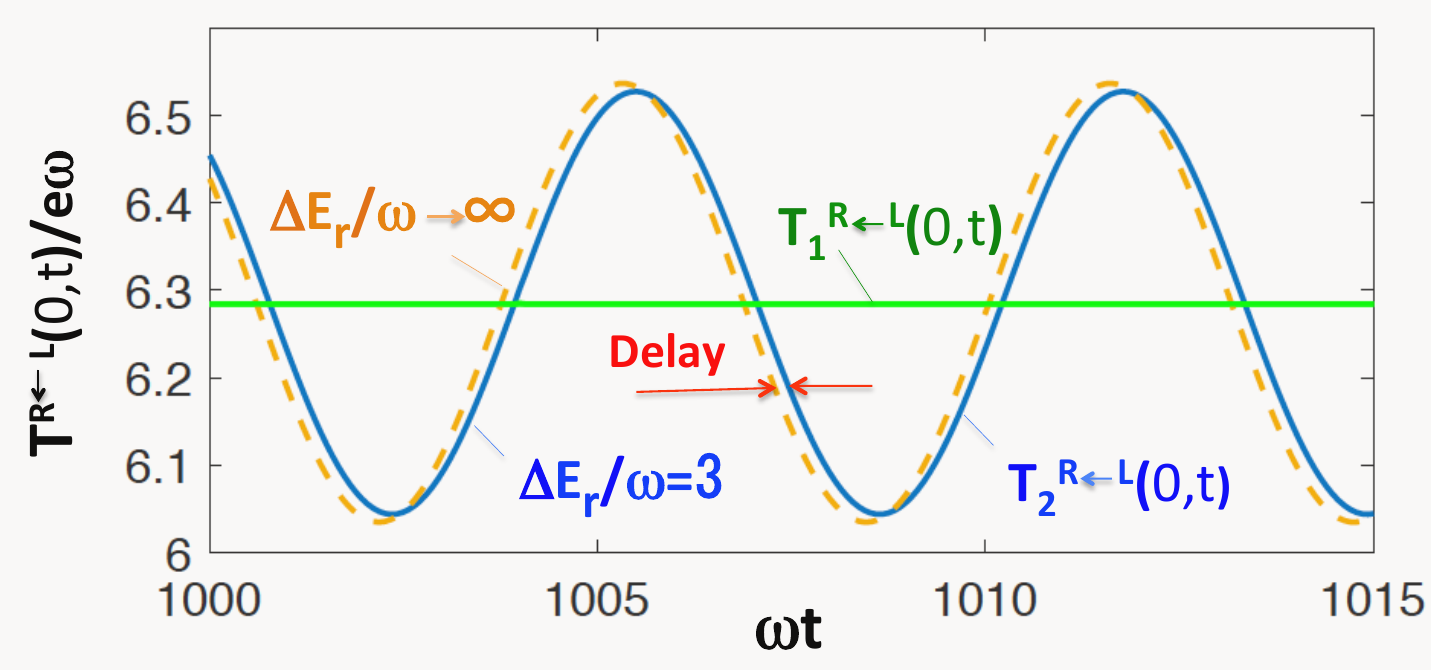}
\caption {Shown by the solid line is $T^{R\gets L_1}(E=0,t)$ for $\Delta E_r/\om=3$ 
and $\Delta E_r/\om\to \infty$. Shown by the dashed line is $T_2^{R\gets L_1}(E=0,t)$
for $\Delta E_r/\om\to \infty$ and by the solid line for $\Delta E_r/\om=3$.
While $T_1^{R\gets L_1}$ is not sensitive to the band width $\Delta E_r$, 
$T_2^{R\gets L_1}$ exhibits a time delay as the band narrows. 
}
\end{figure}
Figure 4 shows both contributions to the transmission probability in the large time limit for $\rho_L=1$ and 
$\rho_R(E_r) =\exp(-E_r^2/\Delta E_r^2)$
at $E=0$. 
The constant current, which depends via $I_1$ only on $\rho(E_r\approx 0)$ (cf. Fig.3a),
barely changes as the band width $\Delta E_r$ narrows. The current's oscillatory component, which depends on  $I_2$, 
does, does however probe the overall shape of $\rho_R(E_r)$ and acquires a time delay [cf. Fig.3b and Eq.(\ref{k-1})]  
 
\end{document}